\documentclass[%
reprint,
amsmath,amssymb,
aps,
prl,
]{revtex4-2}

\usepackage{graphicx}
\usepackage{dcolumn}
\usepackage{bm}

\usepackage{xcolor,hyperref}

\graphicspath{{./figures/}}

\begin{document}
	
	
\title{An Event-based Interpretation of the \\Strain Driven Kovacs Effect in Disordered Materials}

\author{Antoine Faulconnier$^a$}

\author{Jules Chamoy$^a$}
  
\author{No\'e Baup$^a$}

\author{Natan Janke$^a$}

\author{Muhittin Mungan$^{b}$}

\author{Damien Vandembroucq$^{c}$}

\author{Audrey Steinberger$^a$}
\email{audrey.steinberger@ens-lyon.fr}

\author{Caroline Crauste-Thibierge$^{a}$}
\email{caroline.crauste@ens-lyon.fr}

\affiliation{$^a$CNRS, ENS de Lyon, LPENSL, UMR5672, 69342, Lyon cedex 07, France}

\affiliation{$^b$ Institute of Theoretical Physics II, Heinrich-Heine University, 40225 Düsseldorf, Germany}

\affiliation{$^c$PMMH, CNRS, ESPCI Paris, Universit\'e PSL, Sorbonne Universit\'e, Universit\'e de Paris, 75005, Paris, France}

	\date{\today}
	
	\begin{abstract}
	The Kovacs effect under mechanical deformations describes the non-monotonic stress relaxation {following a sudden unloading strain step}. 
	Such stress-relaxations have been observed across a wide range of disordered materials and therefore suggest a common underlying 
	mechanism. Here we present a micro-mechanical analysis of the Kovacs-effect. We perform experiments on two disordered materials, 
	polymer sheets and knitted fabrics. We find that despite their highly different microstructure, both experiments display 
	the characteristic non-monotonic stress relaxation of the Kovacs effect, with the time of occurrence of the stress peak exhibiting the same scaling behavior. 
    Noting that in both materials the relaxation dynamics is controlled by localized rearrangements of the disordered structures, 
    we formulate a simple mesoscopic elastoplastic model of the Kovacs effect, whose relaxation dynamics reproduces remarkably well the findings observed in our experiments. The analysis of our model reveals how the 
    application of a strain step causes an aging of energy barriers along the direction of loading while at the same time rejuvenating those opposite to it, thereby tapping a fountain of youth. This direction-dependent evolution of forward and reverse barriers turns out to be responsible for the non-monotonic stress relaxation. 
	Since our underlying model is event-based and driven by activities at the weakest sites, our results imply that neither temperature nor barrier-crossing times are essential for reproducing the experimentally observed non-monotonic stress relaxations in a broad range of disordered materials.

	\end{abstract}
	
	\maketitle

{\bf Introduction}
\---
Memory effects in glasses and disordered matter have received a growing interest in recent years~\cite{Keim-RMP19,Paulsen-Keim-ARCMP24,Mungan-ARCMP26}. It was found that various experimental and numerical systems subject to oscillatory or random loading, evolve into a regime of reversible plasticity~\cite{keim2014mechanical,Royer49,regev2013onset,fiocco2013oscillatory, Mungan-PRL19, Maloney2021, keim2022ringdown, chenliu2022, Kumar-PRE25, Mungan-PRL25, Chatterjee-NJP26, lindeman2026trainingmemoryrandomlydriven}.  These findings have motivated the development of training and read-out protocols designed to encode (and retrieve) specific mechanical information within disordered materials~\cite{Keim-RMP19, keim2018return, Lahini-PNAS22, keim2022ringdown, Paulsen-Keim-ARCMP24, Kumar-PRE25, Mungan-PRL25, lindeman2026trainingmemoryrandomlydriven}.

An emblematic example of a memory effect in glassy
materials is the occurrence of non-monotonic stress relaxation
observed after a sudden change of volume or temperature. This is the Kovacs
effect,  which was originally observed in volume relaxation of polymer melts under isobaric conditions~\cite{Kovacs-APS63,Kovacs-JPSPP79}. 
In recent years, a strain driven Kovacs effect,
i.e. non-monotonic stress relaxation after a strain step, was
observed in vulcanized rubber \cite{sekimoto2002memory}, structural glasses~\cite{Pineda-NatComm23}, granular
materials~\cite{Jaeger-PRL20}, crumpled
sheets~\cite{Lahini-PRL17}, colloidal glasses~\cite{McKenna-PRL16, mandal2025kovacs},
glassy polymers~\cite{Caruthers-Polymer13}, frictional
interfaces~\cite{Dillavou-PRL18}, as well as collagen networks \cite{ghadai2026kovacs}.

The presence of a similar phenomenology of non-monotonic relaxation in
such a wide range of disordered structures is surprising and suggests a common generic origin. 
The standard approach to non-monotonic relaxation relies on trap-like models \cite{bertin2003kovacs,merlette2023hardening, merlette2025bauschinger} or phenomenological descriptions, such as linear response theory \cite{sekimoto2009internal} or the Amir-Oreg-Imry (AOR) model with its extensions \cite{amir2012relaxation, Lahini-PRL17, Jaeger-PRL20}. In the latter, the relaxation is assumed to be the cumulative effect of an ensemble of independent units with a broad distribution of relaxation times. Common to all of these theoretical approaches is a  description based on relaxation times, which may be introduced directly as in the AOR approach \cite{amir2012relaxation}, or indirectly via a distribution of energy well depths, as in the case of the trap models \cite{bertin2003kovacs}, or they are inferred from an underlying mechanical description \cite{Conca2017, merlette2023hardening, merlette2025bauschinger}. 
The resulting models are therefore  {\em scalar} in nature, i.e. they do not take into account a possible directional dependence of barrier heights in the presence of externally imposed stresses. 

Here we provide a micro-mechanical analysis of the stress-relaxation mechanism. To this end, we perform experiments on
two disordered materials: PolyCarbonate (PC) polymer sheets and nylon knitted fabric. 
For the latter materials, the disorder stem from stick-slip motions at
the thread contacts, resulting in intermittent displacement of stitch blocks with avalanche-like statistics in a stretched knit~\cite{poinclouxPRL2018} and heterogeneous stitch deformations~\cite{fang2026}.  
We show that despite their extremely different microstructures, both experimental systems display the characteristic non-monotonic stress relaxation of the Kovacs effect. Moreover, in both cases the extent of stress recovery and the time of occurrence of the stress peak follow similar trends.

The starting point for the theoretical description of our experimental results is the hypothesis that in both materials 
the relaxation dynamics is controlled by local rearrangements of the
disordered structures. We expect that  by raising or lowering barriers -- along or opposite to the directions of loading -- the externally imposed deformation takes an active role in the process of rearrangements~\cite{Agoritsas-EPJE15}. In such a description, the dynamic heterogeneities reflect the
disordered distribution of local yield thresholds associated with such
plastic events, and these thresholds are therefore direction-dependent~\cite{patinet2016yieldstress, barbot2018yieldstress,Patinet-PRL20,Patinet-ActaMat22, Kumar-PRE25,lindeman2026yieldsurface, patinet2026yieldsurface}. 
We postulate that the non-monotonicity emerges from the concurrent orientational dynamics of local events.

These considerations lead us to propose a simple mesoscopic elastoplastic model for the strain driven Kovacs effect. 
We show that even when
we consider relaxations at very low temperatures and the dynamics is therefore extremal, our model is capable of reproducing the non-monotonic stress relaxations observed in our experiments. We find that the interplay of aging and rejuvenation is at the heart of the stress relaxation. These processes can be traced back to the co-ocurrence of fluctuation-triggered plastic events that can be oriented  along or opposite to the mechanical loading. 

In the following we first report the experimental results obtained on
polymer sheets and knitted fabrics and characterize the strain-induced Kovacs effect obtained in these two systems. We then show that
a similar phenomenology is recovered within
the simple framework of mesoscopic elastoplastic models. We propose an
interpretation of these results based on the concurrent dynamics of
plastic events with orientations along or opposite the direction of loading. Our model is event-based, i.e. discrete both in space and time. We evidence that these ingredients suffice to capture the key features of the non-monotonic stress relaxation.

\begin{figure}
\begin{center}
   \includegraphics[width=0.99\columnwidth]{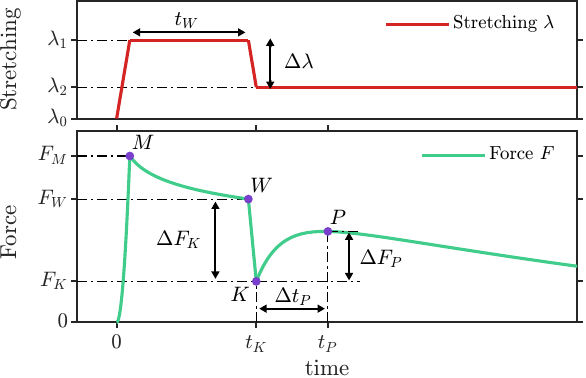} 
\end{center}
\caption{(top) Schematic of the Kovacs two step strain protocol and (bottom) sketch of the resulting force response as function of time with the non-monotonous Kovacs relaxation. Points and quantities of interest are as indicated.} 
\label{fig:protocol-kovacs} 
\end{figure}

{\bf Experimental Results} \--- 
We report the observation of a strain-driven Kovacs effect in two structurally different disordered materials: a polycarbonate (PC) polymer sheet~\cite{Hem-PRE21}  and a knitted fabric~\cite{Crassous-PRL24}. Addditional details about the materials specifics and the experimental set-ups are given in the End Matter.

We subject both materials to the following protocol sketched in Fig.~\ref{fig:protocol-kovacs}: the samples are first loaded at rate $\dot{\lambda}$ up to a given strain $\lambda_1$. The strain is then kept fixed at $\lambda_1$ for a waiting time $t_W$. At the end of this first relaxation step, a (positive or negative) strain step $\Delta \lambda$ is applied to the samples. Note that in our convention $\Delta \lambda > 0$ corresponds to a strain decrease. The new strain value $\lambda_2= \lambda_1 - \Delta \lambda$ is then kept fixed again. The stress is monitored during the whole protocol. 

As shown in Fig.~\ref{fig:protocol-kovacs}, for $t > t_W$, the Kovacs effect consists of a non-monotonic stress evolution leading to the formation of a stress peak before stress relaxation resumes.
In the following, we will focus  on the peak time $\Delta t_P = t_P - t_K$ and its height $\Delta F_P$. In particular, cf. Fig.~\ref{fig:protocol-kovacs}, we define the stress recovery ratio 
\begin{equation}
\alpha_K = \frac{\Delta F_P}{\Delta F_K} =  \frac{F_P - F_K}{F_W - F_K},  
\end{equation}
which measures the ratio of the peak height with respect to the stress change due
to the strain step $\Delta \lambda$.

\begin{figure*}
\begin{center}
\includegraphics[width=\textwidth]{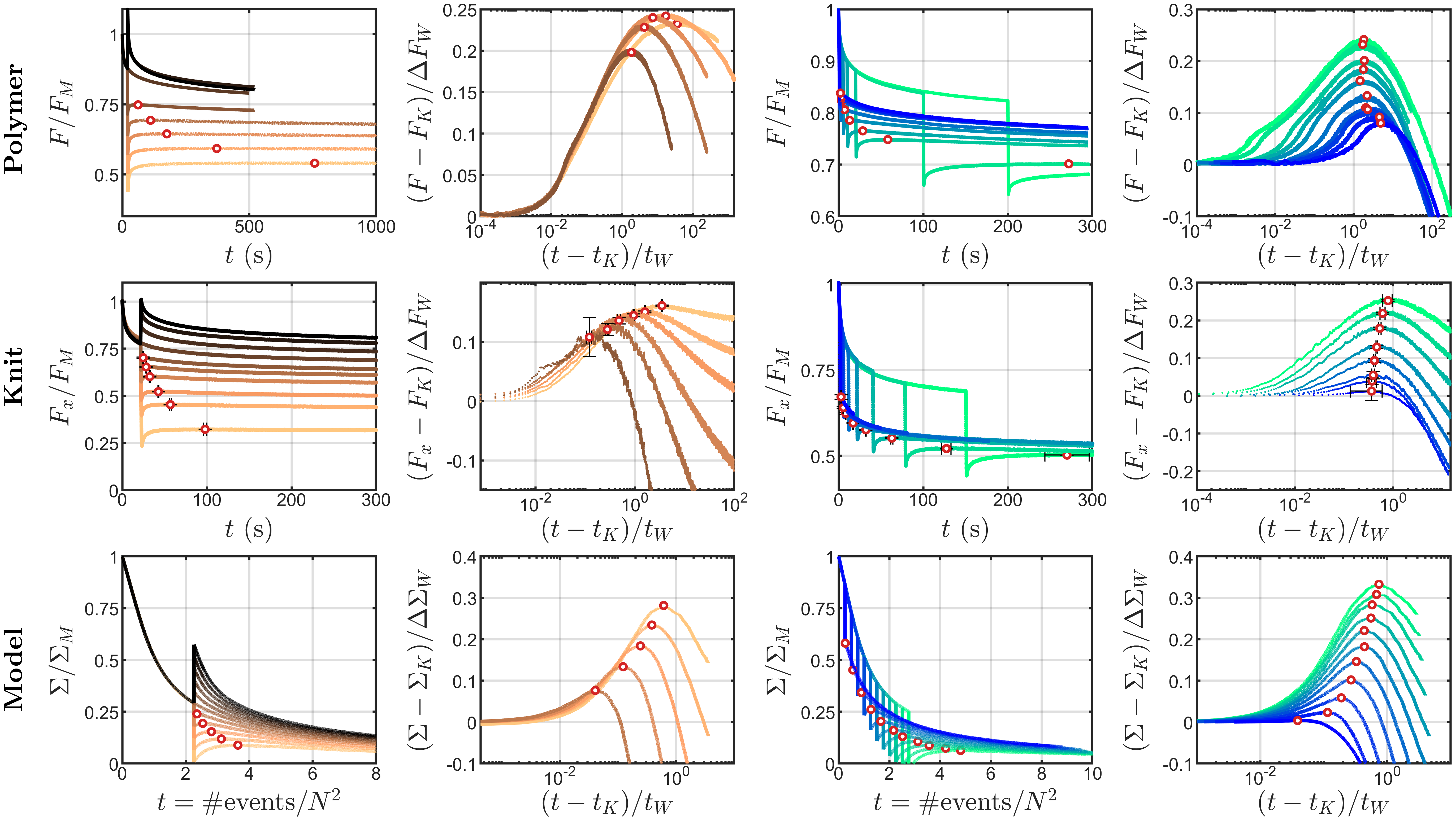}
\end{center}
\caption{Experimental and numerical relaxation response curves. Figures in the first two columns correspond to fixed $t_W$, varying $\Delta \lambda$, and those in the right two columns show relaxations at fixed $\Delta \lambda$, varying $t_W$. The data in the second and fourth columns are the same as in the figures to their right, but with a rescaling as indicated by the axis labels. The first and second rows are experimental results obtained from polymer and knit samples, respectively. The data shown in the third row was obtained from simulations of an elastoplastic model. Color shades from dark to light 
and ranges from blue to green correspond to an increase of the changing parameter: the deformation change $\Delta \lambda$ and waiting time $t_W$ in the first two and last two columns, respectively (the numerical values used for $\Delta \lambda$ and $t_W$ are given in the  experimental and numerical details in the Materials and Methods section). Red circles highlight the location of the Kovacs peak.  
  }
\label{fig:exp-kovacs} 
\end{figure*}

Our experimental findings are presented in Fig.~\ref{fig:exp-kovacs}. The top and middle rows display the results obtained on polymer sheets and knitted fabrics, respectively. The bottom row shows the corresponding results obtained from our numerical simulations, which we will discuss in the next section. The panels in the first column of Fig.~\ref{fig:exp-kovacs} show the effect of a strain step  on stress relaxation for different (positive and negative) choices of $\Delta \lambda$. Under an increase of strain, the stress rises sharply, and stress  relaxation resumes immediately afterwards. This is markedly different from the case when the strain is decreased. Here, after the initial rapid stress drop, a slower non-monotonic stress response is observed.
The panels in the third column of  Fig.~\ref{fig:exp-kovacs} show the stress responses for a given negative strain step amplitude but different waiting times $t_W$. In both experiments, the location of the stress peak $t_P$ appears to increase with $t_W$. These two features, namely the emergence of a stress peak after a negative strain step and the waiting-time dependence of the peak location $t_P$,  constitute the hallmarks of the Kovacs effect. While such results have already been obtained on polymer materials~\cite{Pineda-NatComm23}, to the best of our knowledge, this is the first time that the Kovacs effect has been demonstrated for a knitted fabric.

In the second and fourth columns of Fig.~\ref{fig:exp-kovacs}, we present the Kovacs peak in semi-logarithmic scale after a time rescaling with the waiting time $t_W$ and a force rescaling with the stress step $\Delta F_W$. The time rescaling emphasizes the memory content of the Kovacs effect: despite slight deviations, to first order, we can see from the figures 
in the column four that the peak location scales linearly with the waiting time $\Delta t_P \propto t_W$. We also observe a growing trend of $\Delta t_P$ with the strain step amplitude $\Delta \lambda$. 

\begin{figure}
\begin{center}
   \includegraphics[width=\columnwidth]{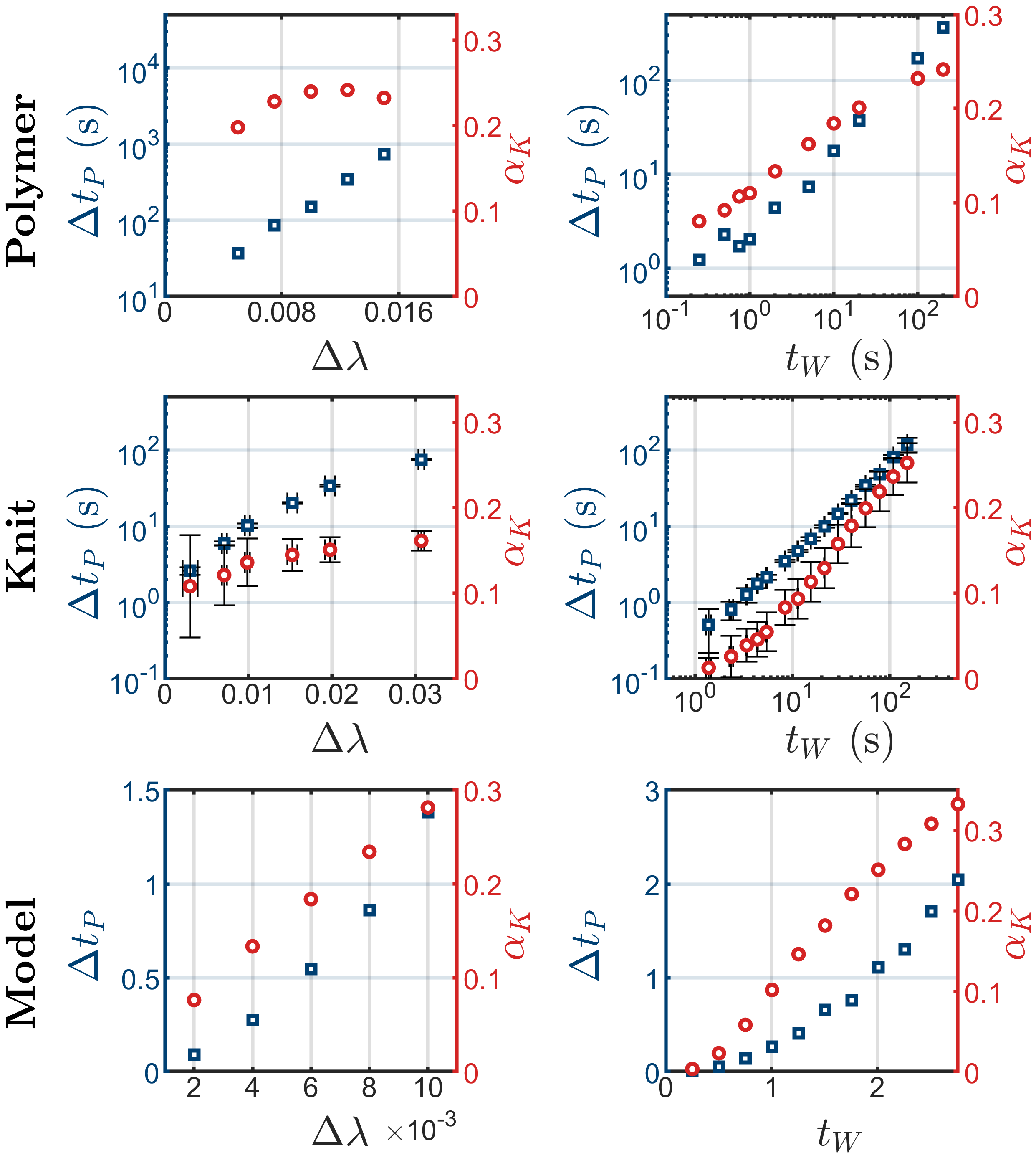}
    \end{center}
\caption{Peak time $\Delta \tau_P$ (blue circles) and stress/force recovery fraction $\alpha_K$ (red squares) as functions of strain step (left column) and waiting time (right column) for the polymer sample (first row), the knit sample (second row) and the elastoplastic model (third row).}
\label{fig:num-kovacs} 
\end{figure}

The quantitative trends extracted from our results are summarized in the first two rows of Fig.~\ref{fig:num-kovacs}, where the first and second rows are the experimental results obtained from the polymer sheets and knits, respectively. Besides the nearly-linear relation between peak and waiting time, as shown by the blue data points in the second column, the recovery ratio $\alpha_K$ grows both with the waiting time and the strain step amplitude (data points in red in first and second column). 
We get $\Delta t_P \propto t_W^a$ with $a \approx 1.0$ for polymer and $a\approx 1.17$ for knits. A close to linear behavior of $\Delta t_P$ with $\Delta \lambda$ is also observed (first column). For the rescaled peak amplitude, we get $\alpha_K \propto \log t_W$ for both the polymer and knits. The dependence of $\alpha_K$ on $\Delta \lambda$ can be fitted by a logarithm, $\alpha_K \propto \log \lambda$ or by a power law $\alpha_K \propto \Delta \lambda^b$ with small exponent $b$. In both cases the fit is only over a narrow range.  

To summarize, the 
polymer sheet and knitted fabrics both exhibit the Kovacs effect with similar quantitative trends. Such similarities obtained on strikingly different disordered materials call for a generic explanation.

{\bf Numerical evidence: strain-driven Kovacs effect in a mesoscale elastoplastic model} \--- 
Our hypothesis is that the observed stress relaxation is due to a sequence of localized plastic rearrangements~\cite{Dyre-RMP06,Lemaitre-PRL14,Lerbinger-PRL22,Dyre-JPCL24,Raufaste-PRL26,Pica-Ciamarra-arxiv2606}. 
For the polymer experiments, relaxation is expected to be controlled by chain mobility at the atomic scale, while for the knits, the frictional interactions at the contact points between interlaced threads are expected to play the key role.

We therefore consider a lattice-based mesoscopic elastoplastic model. Details of the model can be found in Ref.~\cite{Kumar-JCP22} and are summarized in the Materials and Methods section. A short description of the key ingredients of the model is given in the following.

Each cell $\gamma$ of the $N\times N$ lattice  is
assigned two random positive thresholds $\sigma^+_\gamma$ and $\sigma^-_\gamma$.
They define a local elastic branch, i.e. a range of local stresses $[-\sigma^-_\gamma,\sigma^+_\gamma]$
over which the response of the cell is elastic.
Whenever the local stress
$\sigma_\gamma$ reaches one of the two thresholds, an elementary slip of
amplitude $\delta \lambda$ takes place along the unstable
direction. This plastic event induces a global stress change of magnitude
$\delta \Sigma = 2\mu \delta \lambda/N^2$, where $2\mu$ is a fixed elastic modulus. The stress change $\delta \Sigma$  is negative, respectively positive, depending on whether the 
``forward" ($\sigma_\gamma^+$) or ``reverse" ($-\sigma_\gamma^-$) threshold has been crossed. 

Along with this slip, there is 
redistribution of local stresses across the whole lattice. 
This redistribution is long-range and of quadrupolar form~\cite{Eshelby57,Tyukodi-PRL18}, 
based on the Eshelby solution of a
plastic inclusion in a homogeneous elastic matrix. 
We therefore decompose the local stress $\sigma_\gamma = \Sigma
+ \sigma^{int}_\gamma$ in cell $\gamma$ into the (average) global stress $\Sigma$, due to the applied external deformation, and the internal stress $\sigma^{int}$, which is the sum of contributions from successive redistributions as a result of plastic events elsewhere in the sample.

A plastic event consists of a
transition from the current local elastic branch to a new one, which is bounded by its own stress thresholds. 
Therefore, each time a cell $\gamma$ undergoes a plastic event, irrespective of its direction, \emph{both} of its 
two thresholds $\sigma^+$ and $\sigma^-$ are renewed. 
As a result, the disorder landscape of local stress thresholds is annealed: after a plastic event there is no memory of the former elastic branch thresholds~\footnote{this is in contrast with the quenched case considered in \cite{Kumar-JCP22} where one
would retrieve the very same elastic branch after a back and forth
motion}.

For each cell $\gamma$ experiencing an internal stress $\sigma^{int}_\gamma$,  we define the local plastic strengths,
\begin{equation}
\widetilde{x}^+_\gamma = \sigma^+_\gamma - \sigma^{int}_\gamma - \Sigma, \quad \mbox{and} \quad \widetilde{x}^-_\gamma 
= \sigma^-_\gamma + \sigma^{int}_\gamma + \Sigma.
\label{def:dressed-plastic}
\end{equation}
If both $\widetilde{x}^-_\gamma > 0$ and  $
\widetilde{x}^+_\gamma > 0$, the cell $\gamma$ is mechanically stable, and it is so over a range of 
global stresses $-\sigma^-_\gamma - \sigma^{int}_\gamma < \Sigma < \sigma^+_\gamma + \sigma^{int}_\gamma$.

The stability limits of the whole system are then given by
the two extreme values: 
\begin{equation}
\widetilde{g}^\pm = \min_\gamma \widetilde{x}^\pm_\gamma.
\label{def:dressed-gaps}
\end{equation}
We will refer to $\widetilde{g}^+$ and $\widetilde{g}^-$ as the forward and reverse dressed gap, respectively.

Let us consider a stable system under external stress $\Sigma$. We
place ourselves in a limit of vanishing temperature $T \to
0^+$~\cite{Kumar-JCP22}. In such a limit, the lowest energy barrier is
the most likely one to be crossed first. Consider a cell $\gamma$ in a
stable state; the barriers in the forward and reverse directions will
in general scale with the dressed plastic strengths
$\widetilde{x}^\pm_\gamma$.  Specifically, the heights of the barriers
will be of the form $\Delta R_\gamma^\pm \propto \vert \tilde{x}^\pm
\vert^\alpha$, where the exponent $\alpha$ depends on the precise
shape of the well~\cite{Jagla-SM19}.  Independently of the value of
the (positive) exponent $\alpha$, the minimal barrier is defined by
the minimum gap., so that the minimal barrier in the sample is
associated with the minimum dressed gap $\widetilde{g} =
\min(\widetilde{g}^-, \widetilde{g}^+)$.
  
We thus identify the cell and direction where the minimum gap $\widetilde{g}$ is attained and 
  enforce a plastic event at that site and direction. Stress updates and renewal of stress thresholds ensue
  and this procedure is iterated. It is important to emphasize that since each plastic event is a result of crossing either a forward or reverse threshold, it results in a corresponding decrease, respectively increase of the stress.
  
Note that due to renewals and stress redistributions, the 
configuration after a plastic event may be mechanically unstable, i.e. the minimum gap $\widetilde{g} <0$. 
Suppose we start with a mechanically stable configuration so that $\widetilde{g} > 0$. We define a \emph{thermal avalanche} \cite{korchinski2025thermalavalanches} as a sequence of plastic events, which terminates when the gap becomes larger than $\widetilde{g}$.
Letting $k = 1, 2, \ldots$ label successive thermal avalanches, we thus have a sequence of increasing gaps $\widetilde{g}_k$. We refer to the site $\gamma_k$ as the nucleating (triggering) site of the $k$th thermal avalanche, while $s_k = \pm 1$ indicates its triggering direction, with $s_k = 1$ ($s_k = -1)$ referring to a forward (reverse) event.

Associating the height of the barriers with an activation time scale, we get series of relatively fast events
  (thermal avalanches) interspersed by slow triggering events. Note
  that since the barriers increase with $\widetilde{g}_k$, the time scale associated with the
  triggering events keeps increasing with the value of the minimal barriers. We can think of the evolution of the minimal gap from one plastic event to another as a record-breaking process \cite{Glick1978records,ledoussal2009lineartrend,schimmenti2021crecords}: the thermal avalanches are sequences of plastic events between two successive records $\widetilde{g}_k$ and $\widetilde{g}_{k+1}$.

We next perform the same Kovacs protocol that we had applied to the polymer sheets and
knitted fabrics: starting with a poorly annealed sample, we apply a shear strain $\lambda_1$ 
athermally and quasistatically, leading to a stress $\Sigma_M$ (see Materials and Methods for details on the numerical implementation).
Next, the strain $\lambda_1$ is kept fixed and stress
relaxation is performed via thermal avalanches for $n_W = t_W\cdot N^2$ plastic events, 
resulting in a stress
$\Sigma_W$. Finally, a rapid (positive or negative) strain step of amplitude
$\Delta \lambda$ is applied so that the new strain is 
$\lambda_2 = \lambda_1 -\Delta \lambda$, while the stress becomes $\Sigma_K$. The new
strain $\lambda_2$ is kept fixed and stress relaxation by thermal avalanches is allowed to resume. 

The results of applying this protocol to our elastoplastic model are summarized in the bottom row of Fig.~\ref{fig:exp-kovacs} for $\lambda_1 = 0.05$
and different values of $\Delta \lambda$ (first two columns) and $t_W$ (last two columns). The stress
relaxation curves displayed in Fig.~\ref{fig:exp-kovacs} fully
reproduce the Kovacs effect phenomenology obtained experimentally. When the strain is decreased, a
non monotonic stress relaxation is clearly visible, 
with a stress peak whose time of occurrence and height grows with strain
step amplitude and waiting time. The rescaling with waiting time
presented in the second column of the bottom row of Fig.~\ref{fig:num-kovacs} clearly shows that to first
order $\Delta t_P \propto t_W$. The stress recovery ratio $\alpha_K$ also increases with $t_W$ and $\Delta \lambda$. The quantitative trends shown in the bottom row of Fig.~\ref{fig:num-kovacs} indicate a quasi-linear behavior for the stress recovery ratio: $\alpha_K \propto t_W$ and $\alpha_K \propto \Delta\lambda$ while the dependence of the peak time appears to be slightly faster than linear.

Since our model does not take into account time and finite temperatures, no quantitative agreement can be expected between experiments and models. In particular, the dependence on the loading-rate has not been considered in our simplified event-based model while it will undoubtedly affect the relaxation behavior. 

Despite of this, our numerical results are remarkably 
consistent with our experimental results. In particular, we recover that the peak location $\Delta t_P$ scales approximately linearly with the waiting time. This is a strong result, since in the present case the numerical time is nothing but the cumulative number of local plastic events. Assuming activated events, we may assume that a  scaling relation between  number of events (material time) is reasonably robust against the transformation into laboratory time. Interestingly, the stress recovery ratio scales linearly with material time and logarithmically with laboratory time. This is again consistent with a scenario of activated events.  The dependence of peak time and stress recovery ratio with strain step amplitude are also reasonably consistent with the experimental results.

{{\bf Interplay of the directionality of loading and rejuvenation of barriers} \--- Despite its simplicity, our event-based model of plastic rearrangements gives an excellent account of the phenomenology of the Kovacs effect, reproducing the results of our experiments on two structurally very different disordered systems. 
At the same time, our model allows us to identify the mechanism and its key features leading to the non-monotonic relaxation of the stress. 
We find that both the directionality of the loading, which results in an interplay between the forward and reverse gaps, and the rejuvenation of stress thresholds, play a crucial role.

The stress relaxation turns out to be driven by the population of forward and reverse plastic strengths close to their corresponding gaps. These populations trigger avalanches and the triggering events contribute to the change in external stress in opposite directions, with reverse (forward) events raising (lowering) the stress. The net contribution of trigger events to the stress therefore depends on the relative populations of plastic strengths near the gap. At the same time, the events in the ensuing avalanches have an overall tendency to reduce the stress to zero \footnote{As we will show in a companion paper \cite{munganvandembroucq2026longkovacs} this is due to the fact that a positive (negative) stress biases the direction of subsequent plastic events during a thermal avalanche, making them more likely to be forward (reverse) events. This results in a negative feed-back mechanism which drives the external stress towards zero.}. The combined  contributions of the trigger and avalanche events govern the evolution of the stress. However, the renewals as a result of each plastic event also alter the distributions of plastic strengths. 
The thermal relaxation is therefore generated by the \emph{co-evolution} of the stress along with the distributions of forward and reverse plastic strengths. 

The co-evolution of stress and plastic strengths outlined above is rather general and it turns out that it is already at play in a simpler version of our model in which we neglect the redistribution of local stresses following a plastic event. This model can be analyzed theoretically, and substantiates our findings. In the following we will therefore only present and discuss the key elements underlying the non-monotonic stress relaxation observed in our simulations. A companion paper will provide their detailed analysis within the  setting of the simplified model~\cite{munganvandembroucq2026longkovacs}. 

  {\bf Emergence of a hidden symmetry: Isophragmic
  relaxation and minimal barriers \---} Independently of the slip
  direction (forward or reverse) of a triggering event, due
  to rejuvenation and stress redistribution, the subsequent thermal
  avalanche may involve plastic events in either of the two directions. 
  Our numerical simulations reveal a hidden symmetry that emerges as a result of 
  the bi-directionality of the
  slip events: in the course of stress relaxation by thermal avalanches, 
  the minimal barriers in the forward and reverse direction evolve into a steady-state 
  in which they remain of nearly equal height. In other words, from avalanche to avalanche 
  we find that forward and reverse gaps become equal, i.e. $\widetilde{g}^+_k = \widetilde{g}^-_k$ to statistical precision. Moreover, this equality is 
  maintained even though the minimum forward and reverse barriers, and hence the gaps, keep increasing, while at the same time the stress (which modulates these barriers) relaxes. 
  We have called this steady-state regime of relaxation \emph{isophragmic aging}, in order to emphasize the
  emergent equality of the minimal forward and reverse barriers.

The emergent isophragmic regime is evident from Fig.~\ref{fig:isophragmic}, showing simulation results of our elastoplastic model. We track
  the evolution of the dressed gaps $\widetilde{g}^+$ and $\widetilde{g}^-$ from one thermal avalanche to the next under 
  stress relaxation. Around time $t = 1.0$, the forward and reverse gaps become equal and afterwards increase together until the 
  end of the waiting period at $t_W = 2.25$ when the applied deformation is suddenly reduced.
 The statistical hardening resulting from the increase of the gaps
  directly emerges from the exhaustion process at play under extremal
  driving~\cite{BVR-PRL02}. In the present context of stress
  relaxation, it will result in a slow-down of relaxation in real time, since increasing
  barriers imply increasing activation time scales. 

\begin{figure}[t!]
\begin{center}
   \includegraphics[width=\columnwidth]{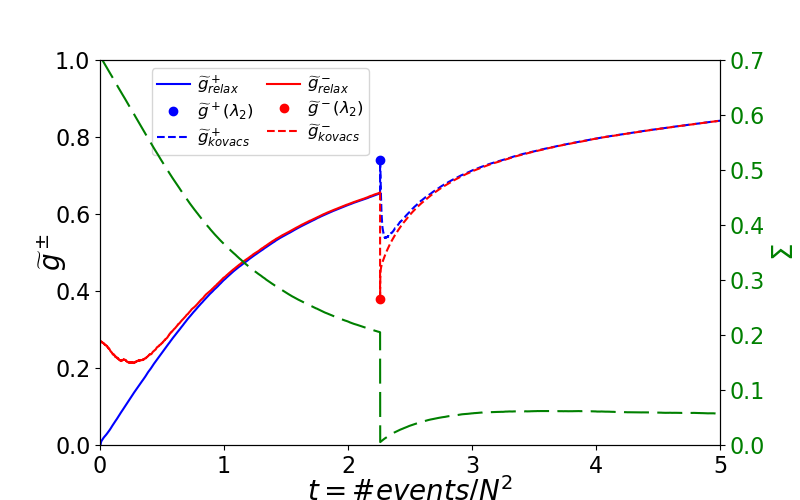}
    \end{center}
\caption{Evolution of the forward and reverse gaps $\widetilde{g}^\pm$, i.e. minimal barriers along (blue) and opposite (red) to the direction of loading, under the two-step Kovacs protocol, cf. Fig.~\ref{fig:protocol-kovacs}. The evolution of the stress is indicated by the dashed line in green. The results were  obtained from the numerical simulation of the elastoplastic model.  The initial strain step to $\lambda_1$ leads to a reverse gap (red)  that is larger then the forward gap, since the developing positive stress raises reverse barriers while lowering forward ones. The subsequent aging during the wait period causes these gaps to move towards each other as the overall stress relaxes. Around $t = 1.0$, both gaps have become equal and grow together. We refer to the aging regime under which forward and reverse gaps remain equal, as isophragmic aging. At time $t_W = 2.25$ the deformation is rapidly reduced to $\lambda_2$. The resulting sudden increase in stress causes opposite jumps in the forward and reverse gaps, as indicated by the blue and red circles. The reverse gaps become lower than the forward gaps, so that avalanches are triggered predominantly by reverse gaps, causing the stress to increase. Isophragmic aging conditions are rapidly restored by time $t \approx 3.0$. The Kovacs stress peak is attained around $t = 3.6$, i.e. well after isophragmic aging has resumed. 
}
\label{fig:isophragmic} 
\end{figure}

  {\bf The stress perturbation leaves a memory in the distribution of barriers \---} Let us now consider a system which experienced relaxation for a
  waiting time $t_W$ and reached state $W$ at stress $\Sigma_W$. Next, we apply a negative
  strain step of magnitude $\Delta \lambda$. This leads to 
  a stress drop of magnitude $\Delta \Sigma_K = 2\mu
  \Delta \lambda$, where $2\mu$ is the elastic modulus. 
  As state $W$ was reached under isophragmic conditions, this 
  implies $\widetilde{g}^+_W = \widetilde{g}^-_W \equiv \widetilde{g}_W$. 
  Immediately after the strain step, we therefore have
  $\widetilde{g}^+_K = \widetilde{g}_W + \Delta \Sigma_K$ and
  $\widetilde{g}^-_K = \widetilde{g}_W - \Delta \Sigma_K$ so that
  $\widetilde{g}^+_K > \widetilde{g}^-_K$. The isophragmic aging condition, i.e. 
  the equality of minimal forward and reverse barriers, does not hold anymore. 
  However, as we can see from Fig.~\ref{fig:isophragmic}, this is only a transient. The same  negative feedback mechanism that 
  had initially led to the establishment of the isophragmic aging regime will cause its rapid 
  re-establishment.
  
  As the symmetry between forward and reverse barriers is transiently broken, two things 
  happen concurrently.  On the one hand, since at first $\widetilde{g}^-_K < \widetilde{g}^+_K$ at $K$, the 
  subsequent thermal avalanches are predominantly triggered by reverse plastic events. Overall, this leads to 
  a tendency for the stress to increase. On the other hand, the renewal of both forward and reverse plastic strengths during thermal avalanches together with the rapid establishment of the isophragmic aging condition implies that the bare forward plastic strengths are allowed to be lower than their minimum value $g^+_W$. Put differently, the reduction of stress by $\Delta \Sigma_K$ has cut the forward plastic strengths  some slack. In this sense, the forward barriers become protected and in fact undergo some rejuvenation, as a result of their renewals during thermal avalanches. With the reduction of stress at $K$, a range of lower forward barriers has become admissible and the stability range of forward barriers thereby is augmented at its lower end. We shall refer to this as the opening of a \emph{cavity}. In Fig.~\ref{fig:isophragmic}, the opening of the cavity is also apparent from the drop of the forward gap below its value at the end of the waiting period at $t = 2.25$, before merging with the reverse gap around $t = 3.0$.

  As the stress relaxation continues under conditions of isophragmic aging, both the forward and reverse gap age, i.e. they become gradually larger. This causes the shrinking of the cavity. Eventually, the minimal gap $\widetilde{g}$ will recover its value $\widetilde{g}_W$ prior to the strain step, and some time later the cavity will have been cleared, i.e. it disappears.   For the numerical results shown in Figs.~\ref{fig:exp-kovacs} and \ref{fig:num-kovacs}, the Kovacs peaks visible in the stress/time graph turn  out to be formed at the time of the clearance of the cavity.  For the simulations shown in Fig.~\ref{fig:isophragmic}, the Kovacs peak occurs at $t_P \approx 3.6$. 

\begin{figure*}
\begin{center}
\includegraphics[width=0.32\textwidth]{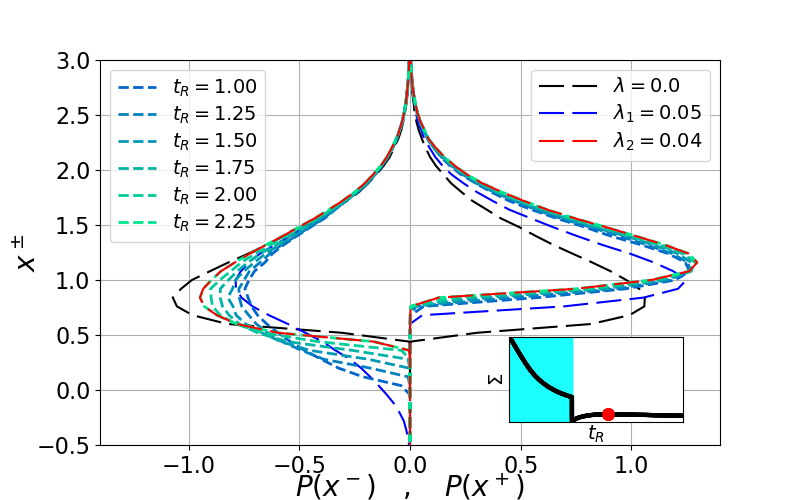} 
\includegraphics[width=0.32\textwidth]{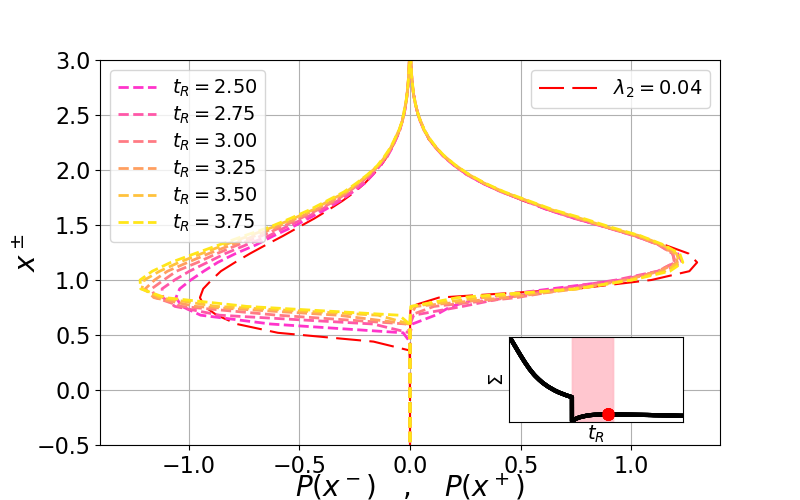} 
\includegraphics[width=0.32\textwidth]{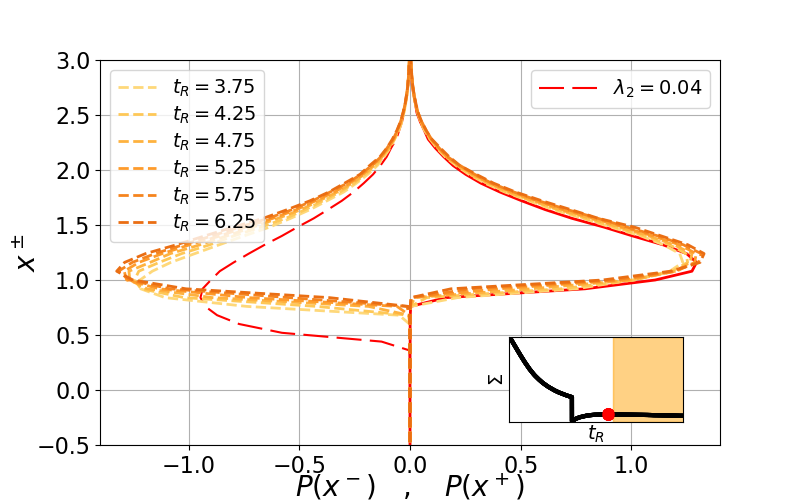} \\
\includegraphics[width=0.49\textwidth]{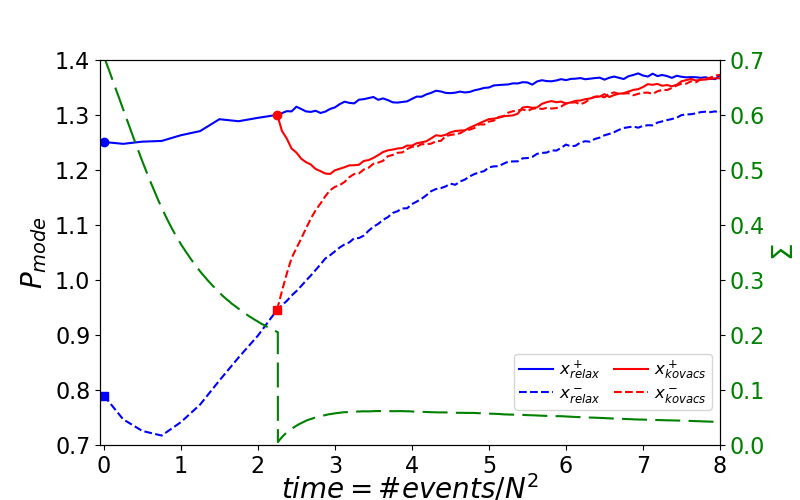} 
\includegraphics[width=0.49\textwidth]{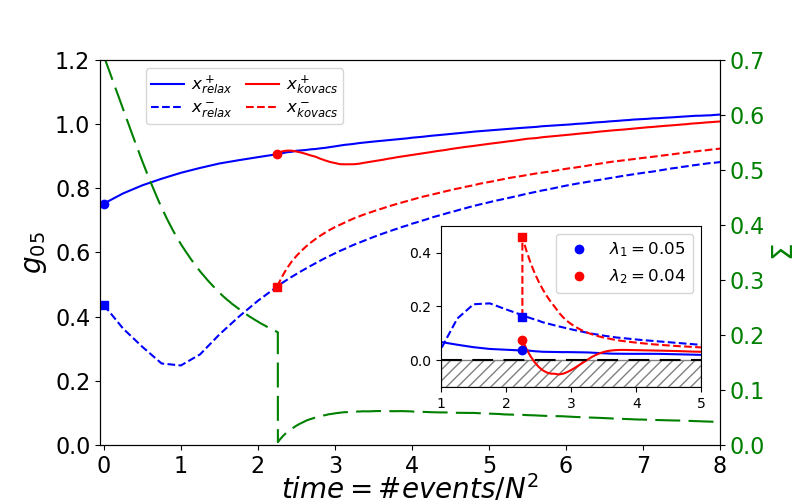} 
\end{center}
\caption{Evolution of the distributions of forward and reverse plastic strengths $P(x^+), P(x^-)$: the insets in the figures of the top row show the evolution of the stress, while the shaded areas indicate the relaxation regime from which the distributions in their main panel were sampled. a) During the relaxation stage, a gradual aging process contracts the distributions toward higher values; b) after strain step, a contrasting evolution takes place. The lower tail of $P(x^-)$ overages while $P(x^+)$ rejuvenates; c) past the Kovacs peak, aging resumes. The contrasting fate of the two distributions is illustrated in d) and e) which show the evolution of the mode and the left front of the distributions, respectively. The evolution of the stress is shown in green (refer to text for further details).
}
\label{fig:interpretation}
\end{figure*}

{\bf Material memory of the waiting time \---}  Beyond the evolution of the minimal barriers, it is of interest to follow the evolution of the
  distribution of local reverse and forward barriers, $x^-$ and $x^+$, upon relaxation and in response to
  stress perturbations. Here $x^\pm$ are the \emph{bare} barriers which do not take into account the contribution 
  from the external stress. The \emph{dressed} barriers are given in terms of the bare ones as $\tilde{x}^\pm = x^\pm \mp \Sigma$.
  
In the course of relaxation under constant strain, the distributions
of bare forward and reverse local plastic strengths $P(x^+)$ and $P(x^-)$
undergo a gradual aging process, whereby the distributions shift towards 
higher values of $x^+,x^-$, and the system hardens.

The evolution of the distributions $P(x^+)$ and $P(x^-)$ along the successive stages of the Kovacs protocol is displayed in Fig.~\ref{fig:interpretation}abc.
Since prior to the strain deformation at $t = 0$ any directional dependence is absent, initially these
two distributions are identical, as indicated by the long-dashed black lines 
in Fig.~\ref{fig:interpretation}a. However, due to the subsequent  
deformation leading to $\lambda_1 > 0$,
$P(x^-)$ and $P(x^+)$ evolve differently (long-dashed blue lines). Low values of $x^+$ are
depleted quickly so that $P(x^+)$ exhibits a finite gap with a sharp
front near the origin.  On the other hand, $P(x^-)$ shows a finite
density at zero and actually the support of the distribution extends
into negative values. This difference in the underlying aging process
originates from a \emph{stress-induced selection bias}: upon forward
loading, only sufficiently high forward thresholds can survive, while low reverse
thresholds get protected. This is in essence the Bauschinger
effect~\cite{Patinet-PRL20,Patinet-ActaMat22}, and consequently the
aging process proceeds differently for the forward and reverse plastic
strengths. The distributions shown in varying shades of blue in 
Fig.~\ref{fig:interpretation}a show their evolution during the waiting phase $t \le t_W = 2.25$
of the Kovacs protocol:

$P(x^+)$ \emph{keeps on aging}. This induces a narrowing of the
(Weibull-like) distribution. In particular, the gap tends to widen; at
the same time the peak of the distribution (the mode) keeps growing slowly
while its location shifts to higher values. 
The solid blue curves in Fig.~\ref{fig:interpretation}d and e, show the evolution 
of the mode of the distribution of forward dressed barriers and the location at its half-maximum, respectively.  

$P(x^-)$ \emph{begins to age}. The first stage of this process consists
of the gradual elimination of the accumulated low reverse plastic
strengths $x^-$ close to the origin. They are replaced by more typical
values of the distribution: a gap forms at the origin while the mode
of the distribution grows without appreciably changing its location.
As a result, we get upon relaxation an increased density of low
reverse plastic strengths to the left of the peak. To first order, the size of this population grows linearly with waiting time as measured by number of plastic events. This near linear growth is reflected in the evolution of the mode of the 
distribution of reverse barriers shown in Fig.~\ref{fig:interpretation}d, that sets in near the onset of isophragmic aging around $t = 1.0$) and continues until the end of the waiting time at $t_W$. This finding is consistent with and confirms our numerical results in 
the bottom right panel of Fig.~\ref{fig:num-kovacs}, demonstrating the close to linear dependence of peak time on waiting time.

{\bf Concurrent aging and rejuvenation: tapping the fountain of youth \---}  What then is the effect of a negative strain step following the waiting phase? As we detail below,
the main consequence is \emph{mechanical selection}, i.e. a
change of survival conditions for the plastic strengths in the forward
and reverse directions. The evolution of these is shown in Fig.~\ref{fig:interpretation}b 
for various times $t_R$ as indicated in the legend. The distributions marked by 
long-dashed lines are the distribution of barriers $x^\pm$ right at the onset of the second 
phase of the Kovacs protocol. The Kovacs peak is attained at $t_R = 3.6$. 

In the reverse direction, an interval of low plastic strengths whose
width is proportional to the strain step gets destabilized. As
explained already above, during the waiting phase of the Kovacs
protocol, the density of low plastic strengths has increased
quasi-linearly upon relaxation so that the number of sites whose
plastic strengths lie in this interval increases with the number of
plastic events. Their accumulated number is therefore proportional to
the material waiting time. The sudden destabilization of this population by the
subsequent negative strain step accelerates the process of aging in
the reverse direction.

While the strain step is destabilizing for plastic events in the
reverse direction, it has a protective effect in the forward
direction.  As we have already seen, an interval of low 
forward plastic strengths that was previously
unstable has become stable as a result of the applied strain step,
leading to a \emph{forward cavity}. 
The opening of the cavity can be seen as
tapping into a fountain of youth. The renewal process accompanying the
elimination of low reverse plastic strengths, causes the emergence of
a population forward plastic strengths that is young, i.e. they lie 
below the forward gap at $t_W$. 

In the spirit of the painting of Dorian Gray in Oscar Wilde's novel,
the development of the Kovacs peak can then be interpreted as a dual
process of accelerated aging and rejuvenation in the reverse and
forward directions, following the disruption of an isophragmic aging
regime through the imposition of a strain step.  Only when the
fountain of youth unlocked by the strain step is turned off again,
does relaxation resume and the stress starts to decrease again.

Lastly, Fig.~\ref{fig:interpretation}c  shows the 
evolution of the distributions beyond the stress peak. We see that after the stress peak has been attained at $t_R = 3.6$, both 
the forward and reverse barriers $x^\pm$ age together again. The evolution of the distributions in the wait phase, and the subsequent phases prior to and after attaining the stress peak can also be captured by tracking the evolution of the mode, i.e. peak of the distribution of forward and reverse barriers and the location where the smaller one of its two half-widths is attained. These evolutions are shown in panels d and e of Fig.~\ref{fig:interpretation}. The lines in blue show the corresponding quantities for the forward (solid) and reverse barriers for pure relaxation, i.e. in the absence of a strain change at $t_W$. The corresponding curves in red show the case when the strain is reduced at $t_W = 2.25$. The inset of Fig.~\ref{fig:interpretation}e shows the rates at which the forward and reverse half-widths change in time, again, under the case of pure stress relaxation (blue) and the Kovacs protocol (red). Note the divergence and subsequent convergence of the rate of changes of the half-widths under pure and Kovacs relaxation for times $t_W \le t \le t_P$. Moreover, the direction of change is opposite for the forward and reverse barriers. As a result of the Kovacs step, the forward half-widths (solid red) temporarily recede, as direct consequence of the opening of the cavity and the accompanying rejuvenation, while the reverse half-widths grow even faster, i.e. they overage. The rate of both approaches those under pure relaxation around the time $t \approx 3.6$ of formation of the Kovac peak.


{\bf Discussion \---} We have presented experimental results for the deformation-driven Kovacs effect in polymer sheets and knitted fabrics. 
Although these two materials have rather different microstructures, the relaxation response to applied deformations is 
remarkably similar, both qualitatively as well as quantitatively. Assuming that these results point towards a general 
underlying mechanism, we formulated a mesoscopic elastoplastic model and found that it reproduces our experimental 
findings. 

Our modeling is based on the assumption that in both materials the relaxation is controlled by rearrangements of the 
local disordered structures. These rearrangements are a result of frictional slip events in the case of the knitted fabrics 
or changes in neighbors between monomers of the polymer sheets \cite{merlette2023hardening, merlette2025bauschinger}. These arrangements can be triggered by applied external 
deformations or thermal activation by crossing barriers. A key ingredient in our modeling 
is that the associated barrier crossings have a directional dependence. An applied stress will lower barriers along the direction of loading, 
while simultaneously raising those in the direction opposite to it. Thus in the presence of a stress, barriers along (opposite) 
the direction of loading are easier (harder) to overcome by thermal activation. We have referred to the barriers when the effect 
of the loading is taken into account as dressed barriers. We distinguish these from the bare barriers, i.e. in the absence of loading, whose properties are material dependent, e.g. the strengths of cross-linking between monomers in the case of the polymer sheets, or the strengths of frictional contacts between threads of the knitted fabrics. 

The main finding from our simulations is that in the presence of mechanical deformations, the stress relaxation by thermal activation quickly 
attains a steady-state regime in which the lowest forward and reverse dressed barriers, i.e. those along and opposite to the direction of 
loading, become equal. This steady state is dynamic, since as a result of the stress relaxation, the system ages: the barriers become 
gradually higher and the mechanical response therefore exhibits hardening. We have called this dynamic relaxation regime isophragmic aging in order to emphasize that the dressed forward and reverse barriers remain equal throughout the relaxation. 

Our model provides a mechanical explanation of the mechanism of the Kovacs effect. In this description, the non-monotonic stress relaxation is a consequence of the perturbation of the steady-state equilibrium established by isophragmic aging. This results in a transient regime at the end of which isophragmic aging is re-established again. 
In particular, a reduction of the applied strain after some waiting time 
$t_W$ leads to a reduction of stress and hence alters the balance of forward and reverse barriers, since  the dressed barriers in the direction opposite to the direction of loading are lowered while those along it are raised. Microscopically, this means that the mechanical contacts giving rise to the creation of reverse barriers are under increased stress, while those associated with the forward barriers are accordingly relieved. This  implies that the 
subsequent stress relaxation affects the evolution of reverse and forward barriers in a different way, causing the former to age even more, while the latter can ``unage'', i.e. rejuvenate. 

As a result of this direction-dependent aging, right after the waiting step in the Kovacs protocol, thermal activation proceeds predominantly via crossings of the reverse barriers, thereby causing an increase in the stress. This continues until aging has proceed far enough that the rejuvenated low-lying reverse barriers have been crossed as well (this is aided by the accompanying increase in stress which gradually lowers them). At this point the system has effectively returned to a state close to the one prior to the change of deformation, and the monotonic stress relaxation resumes. The Kovacs-stress peak emerges as a result of the cross-over between these two aging regimes. A mean-field version of our elastoplastic model reproduces our experimental findings and corroborates this relaxation scenario. A detailed analysis of the mean-field model will be provided elsewhere \cite{munganvandembroucq2026longkovacs}.

Our experimental and theoretical findings point towards ways in which the mechanical properties of disordered materials, in particular 
their mechanical barriers, can be probed or altered experimentally. Such possibilities will be explored in future work.

\emph{Acknowledgments} \--- The authors would like to thank Mokhtar Adda-Bedia,
Stefano Aime, Michel Cloitre, Paolo Edera, Abhishek Gadai, Ken Sekimoto, Sayantan Majumdar,
Maitri Mandal, Rituparno Mandal, Louise Paril, Alice Pelosse and Sasha Schrub-Sewastianow for discussions. NB, NJ and CCT thank St\'ephane Santucci for the use of the Instron tensile machine. AF, JC and AS thank Pascal Metz for improvements on the control and acquisition of the biaxial tensile setup. Both
MM and DV gratefully acknowledge the kind hospitality of the International Centre for Mechanical Sciences
(CISM) as part of their 2026 Città di Udine International
Research Fellowship. In addition, MM acknowledges
the kind hospitality of the Gerasimos Foundation, where
some of this work was carried out. MM was supported
by the Deutsche Forschungsgemeinschaft (DFG, German
Research Foundation) under Projektnummer 587701916.
MM was also supported by travel grants through the
Chaire Meta-Soft, as well as visiting professorships at Paris Sorbonne AOP as well as ENS de Lyon. JC, AF and AS were supported by ANR Grant ANR-23-CE30-0015 FiScal. CCT and AS were supported by "Projet Emergent" at ENS de Lyon and CCT by Tremplin from CNRS. CCT, AS, and DV were supported by ANR Grant ANR26-CE30-5051-02 MecaMem.



\vspace{0.5cm}

{\bf Materials and Methods}

\smallskip

{\bf Experimental Details: traction of polymer (PC) sheets}

We use commercial polycarbonate films of MAKROFOL-DE\textregistered \,   1-1 000000 based on MAKROLON\textregistered \, from Bayer. The films of thickness $125\mu$m  are fully amorphous and macroscopically heterogeneous; the glass temperature is about $T_{g}=150^{\circ}C$. Prior to the experiments, each film is cut into a dog bone shape of size $12\times7$cm with a gauge width of $5$cm.

All the experiments were carried out on a 68SC-1 Instron tensile machine with 2 bar of pressure applied to the clamping jaw.  We perform Kovacs relaxation with $\dot\lambda= 7.5.10^{-3}$ s$-1$,  $\lambda_1 = 1.035$. For the experiments at fixed waiting time, we choose $t_W=20$ s and $\Delta\lambda = -0.0150 , -0.0050 , 0.0000, 0.0050, 0.0075, 0.0100, 0.0125$, $0.0150, 0.0200, 0.0250$. At fixed $\Delta\lambda = 0.0050$, we choose $t_W = 0.5, 1, 2, 5, 10, 20, 50, 100, 200$ s.
\smallskip

{\bf Experimental Details: traction of a 2D knitted fabric}

The knitted fabrics were made from a single cylindrical polyamide filament (Monofil Madeira) with a diameter $140\mu$m, knitted in jersey (stockinette) pattern with an average length of thread per stitch of $9.74$mm, using a knitting machine (Silver Reed SK830), as in~\cite{michel2026}.

The core $50\times 50$ stitches of a larger sample of $70\times 70$ stitches were attached to the moving frame of a biaxial tensile machine using sliding metallic staples as shown in Fig.~\ref{fig:exp_knit}. During a Kovacs protocol as described in Fig.~\ref{fig:protocol-kovacs}, the knit is stretched in the $x-$direction by varying the $\Delta x$ spacing  while the $\Delta y$ one is kept fixed. The force $F_x$ is monitored using strain gauge sensors, and the strain $\lambda$ is defined from the distance between the edges of the lateral staples by image processing as explained in the caption of Fig.~\ref{fig:exp_knit}.

In all experiments, the initial strain was $\lambda_1 = 1.10$. We used the following strains and waiting times for the results shown in Figs.~\ref{fig:exp-kovacs} and \ref{fig:num-kovacs}. For the experiments at fixed waiting time, we chose $t_W = 21.3$ s and considered deformation changes $\Delta \lambda =$ -0.011,-0.007, -0.004, 0.000, 0.003, 0.007, 0.01, 0.015, 0.02 and 0.031. For the experiments with fixed deformation change and variable waiting times, we chose $\Delta \lambda = 0.01$ and let the waiting time vary logarithmically as $t_W =$  1.4, 3.4, 5.4, 11.4, 21.3, 40.3, 78.3 and 150.3 s. 
The protocol was carried out as follows : for each couple of parameters $(t_W, \Delta\lambda)$
we performed five realizations of the Kovacs protocol, as illustrated on Fig.~\ref{fig:protocol-kovacs}. Between each of these realizations, a memory-erasure (reset) protocol was applied to return the system to its initial state.
The curves presented on the linear temporal plots on Fig.~\ref{fig:exp-kovacs} each represent one realization of an experiment at a set of parameter $(t_W, \Delta\lambda$). The curves on the rescaled log-scaled plot on their right are averaged over the five realizations.

\begin{figure}[h]
    \centering
    \includegraphics[width=\linewidth]{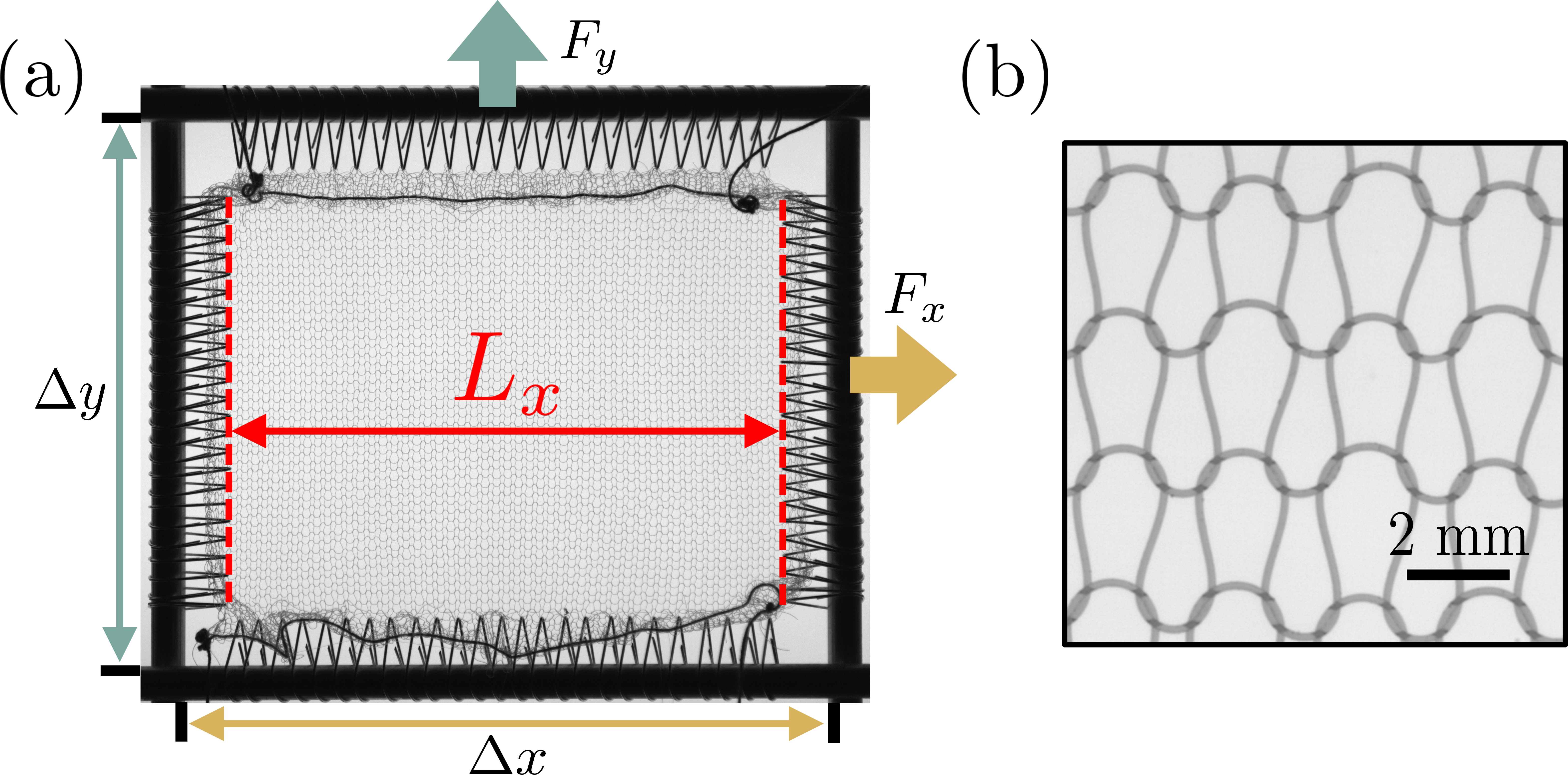}
    \caption{(a) Knit sample mounted on the frame of a biaxial tensile machine and (b) close up photograph of the jersey sample. The stretching of the knit is imposed by the spacing $\lbrace \Delta x, \Delta y \rbrace$ of the frame. Next, the width of the knit $L_x$ is measured from the edge of the staples on both sides through image processing. The strain of the knit is then defined as $\lambda = L_x/L_x^0$, where $L_x^0 = 149.8\pm0.5$ mm is the width of the sample at the reference position $\Delta x(t=0)$, such that $\lambda_0=1$.}
    \label{fig:exp_knit}
\end{figure}

\smallskip

{\bf Numerical Details: 2D elastoplastic model}

In the following we provide additional details on our simulations. We considered a 2d elastoplastic model with $N^2$ mesoscale blocks, whose main features we have described in the main text. We chose $N = 32$ and picked an elastic modulus of $\mu = 10$ for all local elastic branches. Pairs of local stress thresholds $\sigma^\pm_\gamma$ that are renewed as a result of a plastic event at $\gamma$ were drawn independently from a Weibull distribution
\begin{equation}
   r(y) = \left (\frac{y}{\lambda} \right )^{\beta -1 } \, e^{-(y/\lambda)^\beta}, 
   \nonumber
\end{equation}
with $\beta = 2$ and $\lambda = 1$. All numerical results shown were obtained from averages over $500$ realizations of our model. 

Poorly-annealed samples were prepared according to the protocol described in ~\cite{Kumar-JCP22}. These samples were then subjected to the Kovacs two-step protocol, illustrated in Fig.~\ref{fig:protocol-kovacs}. We applied an athermal and quasistatic shear (AQS) strain loading of magnitude $\varepsilon_1$, which was followed by stress-relaxation by thermal avalanches for a duration of $t_W = n_W/N^2$, with $n_W$ being the cumulative number of local plastic events. Details of the AQS protocol are given further below. 
We then performed an AQS (un-)loading of strain (down) up to $\varepsilon_2$, causing a a change of the external stress to $\Sigma_K = \Sigma_W + 2\mu ( \varepsilon_2 - \varepsilon_1)$. Afterwards the system was allowed to resume stress relaxation at the new strain $\varepsilon_2$, which was kept fixed for the remainder of the simulations. 

In all simulations, the initial strain was $\varepsilon_1 = 0.05$. We used the following strains and waiting times for the results shown in Figs.~\ref{fig:exp-kovacs} and \ref{fig:num-kovacs}. For the experiments at fixed waiting time, we chose $t_W = 2.25$ s and considered strains $0.04 \le \varepsilon_2 \le 0.06$, changing $\varepsilon_2$ in increments of $0.0025$ so that $\Delta \varepsilon = \pm 0.0025, \pm 0.005,$ $\pm 0.0075, \ldots \pm0.02$. For the experiments with fixed strain change and variable waiting times, we chose $\Delta \varepsilon = 0.01$ and let the waiting time vary from $t_W = 0.25$ to $t_W =2.75$ in steps of  $\Delta t_W = 0.25$.

We consider a state of our elastoplastic model at an applied shear strain $\varepsilon_0$ resulting external stress $\Sigma_0$. We assume that the configuration is mechanically stable so that $\widetilde{g}^+, \widetilde{g}^- > 0$. 

Under an AQS shear strain $\varepsilon_1$in the forward direction, i.e. $\varepsilon_1 > \varepsilon_0$. We increase the shear strain by an amount $\Delta \varepsilon$ such  that $\Delta \Sigma = \widetilde{g}^+$, i.e  $\Delta \varepsilon_1 = \widetilde{g}^+/(2\mu)$. As a result, the system becomes barely stable in the forward direction. We next identify the least stable block and enforce a plastic event there. This may cause other blocks to become mechanically unstable as well, and we continue to let these undergo plastic events until the system is mechanically stable again. Depending on whether the target strain $\varepsilon_1$ has been reached or not, the procedure is repeated, i.e. we perform a minimum increase in strain so that the system is again barely mechanically stable etc.

\bibliographystyle{apsrev4-1}
\bibliography{bib_Kovacs}

\end{document}